\documentclass[aps,prl,twocolumn,floatfix,10pt,amssymb,amsfont,amsmath,superscriptaddress,float,longbibliography]{revtex4-2}
\usepackage{amsmath,amssymb,amsthm,bm,mathrsfs}
\usepackage{graphicx}
\usepackage{float}
\usepackage{subcaption}

\usepackage{multirow}
\usepackage{feynmp}
\usepackage{caption}
\usepackage{ascmac}
\usepackage{braket}
\usepackage{xcolor}
\usepackage{algorithm}
\usepackage{algpseudocode}
\usepackage{tikz}
\usetikzlibrary{decorations}
\usetikzlibrary{decorations.pathmorphing}
\usetikzlibrary{automata,positioning,arrows.meta,math, patterns}
\usepackage{array}
\usepackage{enumerate}
\usepackage{caption}
\usepackage{enumitem}
\usepackage{ulem}

\theoremstyle{definition}

\usepackage{hyperref}
\begin{document}

\title{Lattice realization of the fermion-rotor model}

\author{Lento Nagano}%
\email{lento.nagano@keio.jp}
\affiliation{Graduate School of Science and Technology, Keio University,\\
Yokohama, Kanagawa 223-8522, Japan}
\affiliation{%
International Center for Elementary Particle Physics (ICEPP), The University of Tokyo, 7-3-1 Hongo, Bunkyo-ku, Tokyo 113-0033, Japan
}%
\author{Atsushi Ueda}
\affiliation{Department of Physics and Astronomy, Ghent University, Krijgslaan 281, 9000 Gent, Belgium}
\author{Fumika Suzuki}
\affiliation{%
International Center for Elementary Particle Physics (ICEPP), The University of Tokyo, 7-3-1 Hongo, Bunkyo-ku, Tokyo 113-0033, Japan
}%
\author{Koji Terashi}
\affiliation{%
International Center for Elementary Particle Physics (ICEPP), The University of Tokyo, 7-3-1 Hongo, Bunkyo-ku, Tokyo 113-0033, Japan
}%
\author{Aaron Chou}
\affiliation{Fermi National Accelerator Laboratory, Batavia, Illinois 60510, USA}
\affiliation{Department of Physics, University of Chicago, Chicago, Illinois 60637, USA}

\date{\today}
\begin{abstract}
   The fermion-rotor model is a simple $(1+1)$-dimensional toy model for monopole-fermion scattering, which was introduced by Polchinski as a continuum theory. Here, we construct a lattice description of the fermion-rotor model. We first show that the interaction term between fermions and a rotor can be mapped to the free fermion Hamiltonian with the Andreev reflection boundary condition, which preserves the axial symmetry. Using the previous lattice realization of Andreev reflection, we obtain the lattice fermion-rotor Hamiltonian. Moreover, we find an exactly conserved charge in the lattice model, corresponding to the combined $U(1)$ symmetry in the continuum theory. Real-time tensor-network simulations show that an incoming fermion produces an outgoing wavepacket with different flavor charges for $N_f=2$, and with fractional flavor charges for $N_f=3$ and 4. Furthermore, the rotor-dressed propagator supports the interpretation of these excitations as twisted-sector states.
\end{abstract}
\maketitle

\section{Introduction}
Defects provide powerful probes of fundamental properties of quantum field theories and quantum many-body systems, such as symmetries and anomalies \cite{gaiotto2015generalized,mcgreevy2023generalized}. A notable example is the Callan--Rubakov effect \cite{rubakov1981superheavy,rubakov1982adler,callan1982dyon,callan1984monopole,Callan:1982ac}, in which magnetic monopoles can catalyze baryon-number-violating processes that would otherwise be highly suppressed, with possible implications for
baryogenesis~\cite{brennan2024monopole}. 

In a long-standing unitarity puzzle in the scattering of chiral fermions on a heavy 't\,Hooft--Polyakov monopole~\cite{t1974magnetic,polyakov1974particle}, a topological defect arising from spontaneous symmetry breaking, the outgoing fermion states are required to carry quantum numbers that are different from those of the initial state and moreover, not even in the original Fock space~\cite{callan1984monopole,kitano2022missing,HamadaKitaharaSato2022,Tong:2026apr}. 
Recent studies have revealed that this puzzle can be understood as the outgoing particle being accompanied by a non-local string attached to the defect~\cite{van2025monopoles,vanBeest:2023mbs,ueda2026perfect,Cordova:2026dtw,Geng:2026qhl}. 
The anomaly allows fermion number to change, while
the non-anomalous symmetries constrain the outgoing
state~\cite{brennan2023callan,loladze2025monopole,Loladze:2025jsq}.

This interplay has been particularly investigated in a simple
$(1+1)$-dimensional model known as the fermion-rotor
model proposed by Polchinski~\cite{Polchinski:1984uw},
in which right-moving Weyl fermions couple to a rotor
at the origin~\cite{affleck1994monopole,loladze2025monopole,Loladze:2025jsq,Hamada:2026jgj,Geng:2026xob}.
(For four flavors, the low-energy scattering is described
by the Maldacena--Ludwig boundary condition
~\cite{Maldacena:1995pq,Tachikawa:2026cxd},
which has also been recently studied on the lattice
~\cite{Numasawa:2026vja,Numasawa:2026bfo,DeVos:2026rii}.)
\begin{figure}[tb]
    \centering
    \includegraphics[width=\linewidth]{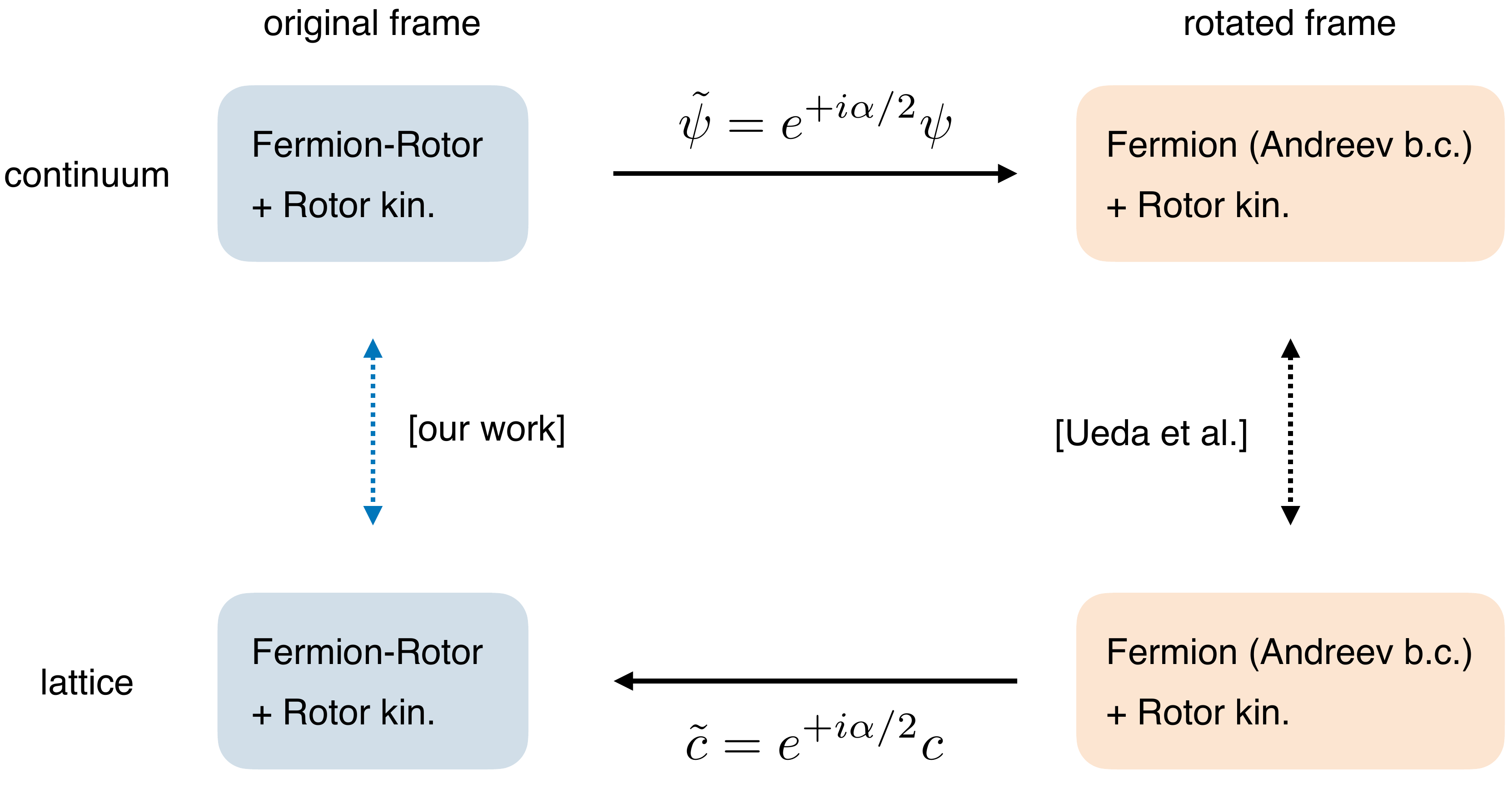}
    \caption{Outline of this paper. The left blue boxes (original frame) are the fermion-rotor model, and the right ones (rotated frame) are free fermions with the Andreev boundary condition. They are related by a vector rotation transformation. The top two boxes are continuum models, and the bottom ones are lattice models. The lattice model for Andreev reflection constructed by Ueda et al.~\cite{Ueda:2026wvc} was used to build the lattice fermion Hamiltonian in the rotated frame. 
    }
    \label{fig:outline}
\end{figure}
In this Letter, we construct a lattice model of the fermion-rotor system.
This provides insights into monopole-fermion scattering from a microscopic picture. In particular, it allows us to understand which properties remain exact at finite lattice spacing and which emerge only in the continuum limit.
Indeed, we show that the combined $U(1)$ symmetry, which is non-anomalous in the continuum model, can be realized exactly in the lattice model.
Furthermore, we perform the numerical simulation using a tensor-network method. Specifically, we use a matrix product state (MPS) to see real-time evolution and observe flavor-changing scattering, as expected from the continuum model.
Although many important aspects of the fermion-rotor model have been well understood analytically, 
our lattice model may provide complementary viewpoints from both theoretical and numerical approaches. 
Moreover, it may also give a first step for potential realizations of the fermion-rotor scattering in digital or analog quantum simulators.
This would also be important for the future study of more complex models, including those involving massive~\cite{brennan2024new,Khoze:2026ueo} or interacting fermions and non-Abelian rotors~\cite{Koundouros:2026rnb}.

The brief workflow of this paper is summarized in Fig.~\ref{fig:outline}.
First, we will show that the continuum fermion-rotor Hamiltonian can be mapped to the free fermion Hamiltonian and rotor kinetic term, along with the Andreev-type boundary condition. The lattice fermion Hamiltonian with this boundary condition was constructed in Ref.~\cite{Ueda:2026wvc}, which contains bulk fermions and a (left) boundary degree of freedom, while the rotor kinetic term is constructed by using the vector charge. Then, using the inverse rotation, we derive the lattice fermion-rotor Hamiltonian.

\section{Continuum theory}
\label{sec:continuum}
\subsection{Unfolded description}
\label{subsec:cont-unfold}
We introduce Polchinski's fermion-rotor model~\cite{Polchinski:1984uw}, mostly following the notation of~\cite{Loladze:2025jsq}.
The model includes right-moving complex
fermions $\chi_i$ ($i=1,\ldots,N_f$ is the flavor index) coupled to a rotor $\alpha(t)$ at the origin. The action is given by
\begin{align}
 S_{\rm unfold}&=\int^{\infty}_{-\infty} dt \int^{\infty}_{-\infty} dx \,i\sum_{i=1}^{N_f}\chi_i^\dagger
 (\partial_{+} +  i\alpha(t) f'(x))\chi_i
 \notag\\&\qquad
 +\frac{I}{2} \int^{\infty}_{-\infty} dt\,\dot\alpha^2\,,
\label{eq:fermion-rotor-action-unfold}
\end{align}
where $I$ is the inertia mass of the rotor and $\partial_{\pm} = \partial_t \pm \partial_x$.
The smooth function $f'(x)$ can be viewed as a regularization of the delta function $\delta(x)$, which satisfies $\int f'(x) dx = 1$, $f(-x)=-f(x)$ and $f(\pm\infty)=\pm1/2$.

The action is classically invariant under a global $U(1)$ symmetry:
\begin{equation}
      \chi_i(t,x) \to e^{i\beta}\chi_i(t,x)\,.
\end{equation}
However, it turns out this symmetry is anomalous.
Indeed, the corresponding current
\begin{equation}
      \mathcal{J}^{(i)}_{\chi} = {\chi}^{\dagger}_i \chi_i\,,\quad
      \mathcal{J}_{\chi} = \sum_{i=1}^{N_f}\mathcal{J}^{(i)}_{\chi}
\end{equation}
satisfies the following anomaly equation
\begin{equation}
      \partial_{+} \mathcal{J}_{\chi} = \frac{N_f}{2\pi} \dot{\alpha}(t) f'(x)\,.
\end{equation}
On the other hand, the following combined $U(1)$ symmetry is non-anomalous:
\begin{align}
      \chi_i(t,x) &\to e^{i\beta f(x)}\chi_i(t,x), \\ 
      \alpha(t) &\to \alpha(t) - \beta\,.
\end{align}
Correspondingly, the following charge is conserved.
\begin{equation}\label{eq:total-charge-fermion-rotor}
      \mathcal{Q}_{\rm tot} = I\dot\alpha + \int_{-\infty}^{\infty} dx f(x) \mathcal{J}_\chi(x)\,.
\end{equation}

One can also derive the following boundary condition by solving the equation of motion in a thin shell close to the origin.
\begin{equation}
 \chi_{i}(t,-0)=e^{i\alpha(t)}\chi_{i}(t,+0)\,.
 \label{eq:cont-bc-rotor-fermion}
\end{equation}

\subsection{Folded description}
\label{subsec:cont-fold}
The fermion-rotor model can also be described in the folded picture, where the infinite line $-\infty<x<\infty$ is folded to have a half line $x\geq0$.
We define the folded Dirac fermion $\psi_i(t,x)=(\psi_{R,i}, \psi_{L,i})$ with $x\geq0$ as
\begin{align}
      \psi_{R,i}(t,x) = \chi_i(t,x),\quad
      \psi_{L,i}(t,x) = \chi^{\dagger}_i(t,-x)\,.
\end{align}
{Note that our convention has a dagger in the definition of~$\psi_{L,i}$. This fold/unfold dictionary is different from the one used in \cite{Ueda:2026wvc}. See Supplemental Materials for details.}
Using these fields, the folded action is given by
\begin{align}
S_{\rm fold}
=&\int dt\int_0^\infty dx\, i\sum_{i=1}^{N_f}
\Big[
\psi_{R,i}^\dagger
(\partial_++i\alpha f'(x))
\psi_{R,i}
\notag
\\
&\qquad
+\psi_{L,i}^\dagger
(\partial_--i\alpha f'(x))
\psi_{L,i}
\Big]
+\frac I2\int dt\,\dot\alpha^2
\label{eq:fermion-rotor-folded-action}
\end{align}
The anomalous $U(1)$ current $J_\chi$ in the unfolded picture corresponds to the axial current in the folded one as
\begin{align}
\varrho^{(i)}_A 
=  \left(
\psi_{R,i}^\dagger\psi_{R,i}
-
\psi_{L,i}^\dagger\psi_{L,i}\right)
\,,\quad
\varrho_A
= \sum_{i=1}^{N_f} \varrho^{(i)}_A\,.
\end{align}
{Correspondingly, the standard charges in the unfolded picture $\mathcal{Q}^{(i)}_{\chi} = \int^{\infty}_{-\infty}dx \mathcal{J}^{(i)}_\chi(x)$ are equivalent to the axial charges $\mathcal{Q}^{(i)}_A=\int_0^{\infty}dx \varrho^{(i)}_A(x)$ in the folded one.} 
Furthermore, the conserved charge associated with the combined $U(1)$ symmetry is 
\begin{align}
    \mathcal{Q}_{\rm tot} 
     = I\dot{\alpha} + \int_0^{\infty} dx \, f(x) \varrho_V(x)\,,\label{eq:total-conserve-charge-cont-folded}
     \\
     \varrho_V(x) = \sum_{i=1}^{N_f} \left(
\psi_{R,i}^\dagger\psi_{R,i}
+
\psi_{L,i}^\dagger\psi_{L,i}\right)\,.
\end{align}

Finally, the boundary condition in the folded picture at $x=0$ is given by
\begin{align}\label{eq:bc-cont-folded-unrotated}
\psi_{L,i}(t,+0)=e^{-i\alpha(t)}\psi^{\dagger}_{R,i}(t,+0)\,.
\end{align}

\subsection{Rotated frame}
\label{subsec:rotated-frame}
To introduce the rotated frame, we first move on to the Hamiltonian formulation. The Hamiltonian $H=H_{\rm F} + H_{\rm kin}$ is written as
\begin{align}
     {H}_{\rm F} &=\int_0^\infty dx\sum_{i=1}^{N_f} \Big[ -i\psi_{R,i}^\dagger\partial_x\psi_{R,i}
+i\psi_{L,i}^\dagger\partial_x\psi_{L,i}\notag\\&+\alpha f'(x) \left(\psi_{R,i}^\dagger\psi_{R,i} -\psi_{L,i}^\dagger\psi_{L,i}\right) \Big]\,,
\\
H_{\rm kin} &= \frac{\Pi^2}{2I}\,, 
\end{align}
where $\Pi=I\dot{\alpha}$ is the canonical momentum of a rotor variable satisfying $[\alpha,\Pi]=i$.
Now, we consider the variable transformation $\tilde{\psi}  = e^{+i\alpha(t)f(x)} \psi$ to move on to the rotated frame.
Then the fermion term becomes
\begin{align}\label{eq:H-ferm-cont-rotated}
H_{\rm F}&=
    \int_0^\infty dx\sum_{i=1}^{N_f} \left( -i\tilde{\psi}_{R,i}^\dagger\partial_x\tilde{\psi}_{R,i} +i\tilde{\psi}_{L,i}^\dagger\partial_x\tilde{\psi}_{L,i}\right) \,,
\end{align}
which is nothing but the free massless fermion Hamiltonian. 
Moreover, the boundary condition~\eqref{eq:bc-cont-folded-unrotated} in this frame is given as~$\tilde{\psi}_L(t,+0)=\tilde{\psi}_R^\dagger(t,+0)$. This is an axial symmetry-preserving boundary condition and is known as Andreev reflection.

On the other hand, the rotor momentum with the correct commutation relation $[\tilde{\psi},\tilde{\Pi}]=0$ has to be shifted as~\footnote{The same relation can also be derived from the rotated Lagrangian $\tilde{L}$ as $\tilde{\Pi}=\partial \tilde{L}/\partial \dot{\alpha}$.}
\begin{equation}
    \tilde{\Pi} = \Pi + \frac{1}{2}\mathcal{Q}_V\,,
    \quad 
    \mathcal{Q}_V = 2\int_0^{\infty}dxf(x)\varrho_V(x)\,.
\end{equation}
One can show that $\tilde{\Pi}$ is conserved in this frame and indeed $\tilde{\Pi}=\mathcal{Q}_{\rm tot}$~\footnote{In finalizing the manuscript, we were aware of the paper~\cite{Geng:2026xob}, where the authors used the same rotation as a canonical transformation and pointed out $\tilde{\Pi}$ is conserved.}. The rotor kinetic term in the rotated frame is thus given as 
\begin{equation}\label{eq:H-kin-cont-rotated}
    H_{\rm kin} = \frac{1}{2I}\left(\tilde{\Pi} - \frac{1}{2}\mathcal{Q}_V\right)^2\,.
\end{equation}

\section{Lattice Hamiltonian}
\label{sec:lattice}

\subsection{Construction of lattice Hamiltonian}
We have explained that the fermion Hamiltonian term~$H_{\rm F}$ in the rotated frame~\eqref{eq:H-ferm-cont-rotated} is described by a massless free fermion with Andreev boundary conditions.
The corresponding lattice Hamiltonian was constructed in~\cite{Ueda:2026wvc}, which is given by~\footnote{We use the same symbols for $H,\alpha,\Pi$ to represent both lattice and continuum variables, while the different symbols are used for $(\mathcal{Q},\mathcal{J},\varrho)$ and $(Q,J,\rho)$.}
\begin{align}
H_{\rm F}
&={H}_{\rm bulk} + {H}_{\rm left}\,\label{eq:lattice_rotor_model},
\\
{H}_{\rm bulk}&
=-i{J}
\sum_{i=1}^{N_f}\sum_{n=2}^{L-1}(\tilde{c}^{(i)\dagger}_n \tilde{c}^{(i)}_{n+1}-\tilde{c}^{(i)\dagger}_{n+1} \tilde{c}^{(i)}_n)
\,,
\\
{H}_{\rm left}&
=-i{g}\sum_{i=1}^{N_f}\beta^{(i)}_{\rm act}(e^{i\pi/4}\tilde{c}^{(i)}_2 + e^{-i\pi/4}\tilde{c}^{(i)\dagger}_2)
\,,
\end{align}
where $\tilde{c}^{(i)}_n$ is a bulk complex fermion obeying~$\{\tilde{c}^{(i)}_n,\tilde{c}^{(j)\dagger}_m\} = \delta_{mn}\delta_{ij}$ and $\beta^{(i)}_{\rm act}$ is boundary a Majorana fermion satisfying $\{ \beta^{(i)}_{\rm act}, \beta^{(j)}_{\rm act}\}=2\delta_{ij},\,\{\beta^{(i)}_{\rm act},\tilde{c}^{(j)}_n\}=0$.
We also have to add a decoupled Majorana fermion $\beta_{\rm obs}$ with $\{\beta_{\rm obs}, \beta^{(i)}_{\rm act}\}=\{\beta_{\rm obs},\tilde{c}_n^{(i)}\}=0$ so that the model has a consistent fermion parity for odd $N_f$~\cite{Ueda:2026wvc}. The fermion parity operator will be defined later.

The vector $U(1)_V$ charge is given by
\begin{align}
Q_V&=
\sum_{i=1}^{N_f}\sum_{n=2}^{L}\left(\tilde{c}_n^{(i)\dagger}\tilde{c}^{(i)}_n-\frac{1}{2}\right)
\end{align}
This is preserved in the bulk $[Q_V, H_{\rm bulk}]=0$, but not at the left boundary $[Q_V, H_{\rm left}]\neq 0$.
On the other hand, the axial $U(1)_A$ charge is given by~\cite{Chatterjee:2024gje,Ueda:2026wvc}
\begin{align}
Q_A
=\frac{i}{2}\sum_{i=1}^{N_f}
\left[
\beta_{\mathrm{act}}^{(i)}\tilde b_2^{(i)}
+\sum_{n=2}^{L-1}\tilde a_n^{(i)}\tilde b_{n+1}^{(i)}\right]\,,
\end{align}
where we decomposed $\tilde{c}_n$ into Majorana fermions $\tilde{c}_n = \frac{\tilde{a}_n+i\tilde{b}_n}{2}$.
In contrast to the $U(1)_V$ symmetry, this is preserved even in the lattice fermion Hamiltonian as $[Q_A, H_{\rm F}]=0$ {for $g/J=1/\sqrt{2}$}~\footnote{If one considers the finite chain, the right boundary breaks the axial symmetry. However, this can be cured by adding a boundary term, or considering the semi-infinite chain.}.
{Other values of~$g/J>0$ break axial symmetry at the lattice level, but it is recovered in the continuum limit}, consistent with the axially symmetric boundary condition $\tilde{\psi}_L = \tilde{\psi}^{\dagger}_R$~\cite{fidkowski2012universal}. See Table~\ref{tab:charge-conservation} for the summary of the symmetries.

Next, the lattice rotor kinetic term in the rotated frame (corresponding to Eq.~\eqref{eq:H-kin-cont-rotated}) can be constructed using the vector charge as
\begin{align}
H_{\rm kin} = \frac{1}{2I}\left[\tilde{\Pi} - \frac{1}{2}Q_V\right]^2\,.
\end{align}
This term breaks the axial symmetry since $[Q_A, Q_V]\neq 0$, and changes the quantum number in the scattering.

Finally, we ``unrotate'' the operators via
\begin{align}\label{eq:unrotate-transform-lattice}
\tilde{c}_n = e^{i\alpha/2} c_n\,, \quad
\tilde{\Pi}= \Pi  + \frac{1}{2}Q_V\,. 
\end{align}
Then we obtain the fermion-rotor Hamiltonian $H=H_{\rm F} + H_{\rm kin}$ in the original frame by substituting Eq.~\eqref{eq:unrotate-transform-lattice} into the Hamiltonian in the rotated frame as,
\begin{align}
{H}_{\rm left}
&=
-i{g}
\sum_{i=1}^{N_f}
\beta^{(i)}_{\rm act}
\Big[e^{i\pi/4}e^{+i\alpha/2}c^{(i)}_2 
\notag \\ &\qquad\qquad\qquad\qquad
+ e^{-i\pi/4}e^{-i\alpha/2}c^{(i)\dagger}_2\Big]\,.\label{eq:model1}
\\
{H}_{\rm bulk} &= -i{J}\sum_{i=1}^{N_f}\sum_{n=2}^{L-1}(c_n^{(i)\dagger} c^{(i)}_{n+1}-c_{n+1}^{(i)\dagger} c^{(i)}_n)\label{eq:model2}
\\
{H}_{\rm kin} &= \frac{1}{2I}\Pi^2\,,\label{eq:model3}
\end{align}
where $[\alpha,\Pi]=i$.
In this frame, the vector and axial charges are given as
\begin{align}
    Q_V &= 
\sum_{i=1}^{N_f}\sum_{n=2}^{L}\left({c}_n^{(i)\dagger}{c}^{(i)}_n-\frac{1}{2}\right)\,,
\\
Q_A &=  
\frac{i}{2}\sum_{i=1}^{N_f}\Bigg[
\beta_{\rm act}^{(i)}
\left(
\sin\frac\alpha2\,a_2^{(i)}
+\cos\frac\alpha2\,b_2^{(i)}
\right)
\notag \\
&+\sum_{n=2}^{L-1}
\left(
\cos\frac\alpha2\,a_n^{(i)}
-\sin\frac\alpha2\,b_n^{(i)}
\right)\\
&\qquad\qquad\times
\left(
\sin\frac\alpha2\,a_{n+1}^{(i)}
+\cos\frac\alpha2\,b_{n+1}^{(i)}
\right)
\Bigg].
\end{align}
Whether these charges are preserved in each Hamiltonian term is the same as in the rotated frame (see Tab.~\ref{tab:charge-conservation}).
Moreover, the total conserved charge, corresponding to the continuum counterpart~\eqref{eq:total-conserve-charge-cont-folded}, is given by
\begin{align}
      Q_{\rm tot} &= \Pi + \frac{1}{2}Q_V\,,
      \label{eq:lattice-total-charge}
\end{align}
which is actually equivalent to $\tilde{\Pi}$.
Notably, this is exactly conserved even at the lattice level,~$[H,Q_{\rm tot}]=0$.
\begin{table}[t]
\centering
\caption{
Symmetry in the lattice fermion-rotor model.
Symbols $\checkmark$ and $\times$ denote conserved and broken, respectively.
The Hamiltonians are defined as $H_{\rm F}=H_{\rm bulk}+H_{\rm left}$ and
$H_{\rm FR}=H_{\rm bulk}+H_{\rm left}+H_{\rm kin}$.
We also assume a semi-infinite chain, or we ignore the symmetry-breaking contribution from the right boundary.
{The axial symmetry is exactly preserved in $H_{\rm F}$ only for the specific coupling value $g/J=1/\sqrt{2}$ (marked as $\star$) and emergent for other values.}
}
\begin{tabular}{c|ccc|cc}
& $H_{\rm bulk}$
& $H_{\rm left}$
& $H_{\rm F}$
& $H_{\rm kin}$ & $H_{\rm FR}$ 
\\
\hline
$Q_V$
& $\checkmark$ & $\times$ & $\times$ & $\checkmark$ & $\times$  \\
$Q_A$
& $\times$ & $\times$ & $\checkmark^{\star}$ &$\times$ & $\times$  \\
$Q_{\rm tot}$
& $\checkmark$ & $\checkmark$ & $\checkmark$ & $\checkmark$ & $\checkmark$ \\
\end{tabular}
\label{tab:charge-conservation}
\end{table}

\subsection{Fermion parity}
\label{subsec:fermion-parity}
As we explained before, the decoupled Majorana mode~$\beta_{\rm obs}$ is introduced to give a well-defined fermion parity operator for odd $N_f$~\footnote{We do not have to include $N_f$ decoupled Majorana modes, since $Nf-1$ modes can be paired and completely removed. They are not required for even $N_f$ for the same reason.}.
Specifically, the fermion parity operator is defined as 
\begin{align}
P_{\rm F}&=P_{\rm bulk}P_\beta\,,
\\
P_{\rm bulk}&=(-1)^{\sum_{i=1}^{N_f}\sum_{n=2}^{L} c^{(i)\dagger}_n c^{(i)}_n}\,,
\\
P_\beta&=
(-1)^{\sum_{j=1}^{\lceil N_f/2 \rceil}c_{\beta}^{(j)\dagger}c_{\beta}^{(j)}}\,,
\end{align}
where
\begin{align}
c^{(j)}_{\beta}
=
\frac{\beta_{\rm act}^{(2j-1)}+i\beta_{\rm act}^{(2j)}}{2} \,,\quad j =1,\cdots, \lfloor N_f/2 \rfloor\,,
\end{align}
for arbitrary $N_f$, and 
\begin{align}
c^{((N_f+1)/2)}_{\beta} = \frac{\beta_{\rm act}^{(N_f)}+i\beta_{\rm obs}}{2}
\end{align}
for odd $N_f$.
This satisfies
\begin{align}
P_{\rm F}^2=1,\qquad
P_{\rm F}\gamma P_{\rm F}^{-1}=-\gamma,
\end{align}
for fermion operators $\gamma\in\{c^{(i)}_n,\beta_{\rm obs},\beta^{(i)}_{\rm act}\}$.
Therefore, the fermion parity defined in this way is conserved in the fermion-rotor Hamiltonian, i.e.,~$[H_{\rm FR},P_{\rm F}]=0$.
\begin{figure}[bt]
    \centering
    \includegraphics[width=\linewidth]{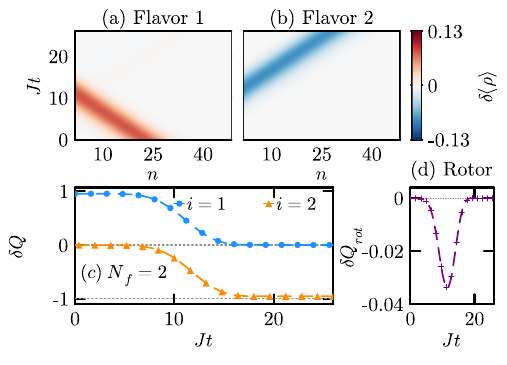}
    \caption{The scattering process for the $N_f=2$ case. The observables are defined in Eq.~\eqref{eq:observable-simulation}.
    The incident particle in the first flavor is scattered as a hole of flavor 2. (a) and (b): local charges for each flavor; (c) and (d) total charge for each flavor and rotor. The dotted horizontal lines are outgoing charges derived from the continuum theory.}
    \label{fig:Nf2}
\end{figure}

\begin{figure*}[tb]
    \includegraphics[width=\linewidth]{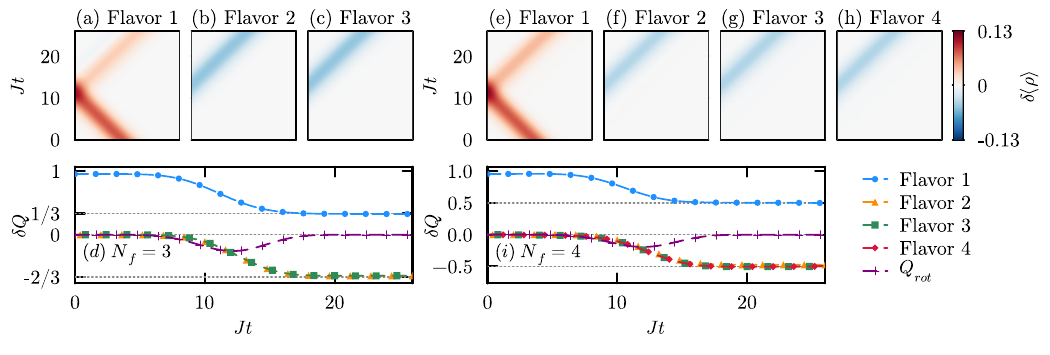}
    \caption{The scattering process for the $N_f=3$ (a-d) and $N_f=4$ (e-i) cases. After sufficient time, the remaining charge of the rotor becomes zero, and the outgoing charges approach the theoretical fractional charges. (a-c) and (e-h): local charges for each flavor; (d) and (i) total charge for each flavor and rotor. The dotted horizontal lines are outgoing charges derived from the continuum theory.}
    \label{fig:Nf34}
\end{figure*}
\subsection{Compact rotor condition}
{Since the rotor variable originally comes from the combined~$U(1)$ transformation, it should satisfy $\alpha\sim\alpha+2\pi$.}
Following Polchinski~\cite{Polchinski:1984uw}, we impose this condition
by requiring the following condition on the wavefunction $\ket{\Psi_\theta}$,
\begin{align}
\Omega\ket{\Psi_\theta}=e^{i\theta}\ket{\Psi_\theta}\,,
\quad
\Omega=e^{2\pi i Q_{\rm tot}}P_{\rm F}.
\end{align}
Therefore, if one restricts the Hilbert space to the subspace with a fixed total charge $q$, parity $p=\pm1$, the compact rotor condition becomes
\begin{equation}
e^{2\pi i q} = p e^{i\theta}\,.
\end{equation}
As a result, the allowed values of $q$ are given by
\begin{align}
q = \frac{\theta}{2\pi} + \frac{1}{4}(1-p) + m,\quad m\in\mathbb{Z}.
\end{align}
{We will focus on $\theta=0$ in this Letter, and leave the study of other values for future work.}

\section{Numerical Simulation}\label{sec:numerical-simulation}
To follow the scattering of a fermion from the rotor, we simulate the real-time dynamics of the lattice fermion-rotor model defined in Eqs.~(\ref{eq:model1}-\ref{eq:model3}), using matrix product state (MPS). We first obtain the ground state $|\mathrm{GS}\rangle$ using the density matrix renormalization group (DMRG)~\cite{PhysRevLett.69.2863}. On this ground state, we prepare an incoming flavor-1 fermion by applying the wave-packet operator
\begin{equation}
    \hat{W}_x = \sum_n e^{-(n-x)^2/\sigma^2} e^{ikn} c^{(1)}_{n}.
\end{equation}
The resulting wave packet is centered at $x$, with central momentum $k$ and a spatial width set by $\sigma$. We then evolve the state as $|\psi(t)\rangle \propto e^{-iHt}\hat{W}_x|\mathrm{GS}\rangle$ using the time-dependent variational principle (TDVP)~\cite{PhysRevLett.107.070601} and track the local charge of each flavor as the wave packet approaches and scatters from the rotor. 
During the simulation, we truncate the rotor basis as $| \Pi| \leq K/2$ with~$K=4$~\footnote{The $K$ dependence and convergence in the ground state preparation are shown in the Supplemental Material.}.
The charges in the plots are defined by 
\begin{align}\label{eq:observable-simulation}
\rho^{(i)}_{n}
=\frac{i}{2}a_n^{(i)}b_{n+1}^{(i)}\,,\quad
Q^{(i)}(t)=\sum_{n=2}^{L-1} \braket{\rho_n^{(i)}}_t\,,
\end{align}
with $\braket{\bullet}_t=\braket{\psi(t)|\bullet |\psi(t)}$ and $\delta \braket{\bullet} = \braket{\psi(t)|\bullet |\psi(t)} - \braket{\rm GS|\bullet |\rm GS}$.
They correspond to $\mathcal{J}^{(i)}_{\chi}$ and $\mathcal{Q}^{(i)}_{\chi}$ in the unfolded picture ($\varrho^{(i)}_{A}$ and $\mathcal{Q}^{(i)}_{A}$ in the folded picture) in the continuum limit.
In this convention, the incoming state has $(Q^{(1)},Q^{(2)},\cdots)=(+1,0,0,\cdots)$ in the continuum limit.
Also, the rotor charge is defined as $Q_{\rm rot } = 2\braket{\Pi}_t$.
See the Supplemental Material for details.

For $N_f=2$, field theory predicts an outgoing charge vector of $(\mathcal{Q}^{(1)}_{\chi},\mathcal{Q}^{(2)}_{\chi})=(0,-1)$, corresponding to a single flavor-2 hole~\cite{affleck1994monopole}. We observe this conversion directly in Fig.~\ref{fig:Nf2}(a,b), where an incoming flavor-1 fermion gives rise to an outgoing flavor-2 hole. The time traces in panels~(c) and~(d) show how the rotor participates in this process. As the incoming fermion reaches the rotor, the rotor absorbs charge and accelerates. It subsequently releases energy as the flavor-2 hole propagates away.

The rotor exhibits similar dynamics for $N_f=3$ and $4$, as shown in Fig.~\ref{fig:Nf34}. In these cases, however, the outgoing wave packet carries fractional charge in each flavor. Field theory predicts the charge vectors $(1/3,-2/3,-2/3)$ for $N_f=3$ and $(1/2,-1/2,-1/2,-1/2)$ for $N_f=4$~\cite{Loladze:2025jsq,WeiZheng2026}. No elementary excitation of the original fermionic theory carries these quantum numbers. They admit a natural interpretation in terms of an excitation in a so-called twisted sector, given by a fermion attached to a topological string that ends on the rotor~\cite{AntinucciEtAl2026}. Thus, even after the rotor returns to its initial charge, 
the string places the outgoing fermion in a twisted sector. 

In the Supplemental Material, we provide further evidence that the outgoing particle is in the twisted sector in terms of the correlation function.

\section{Conclusion and outlook}
\label{sec:conclusion}
In this Letter, we derive the lattice formulation of the folded 
fermion-rotor model.
We show that our lattice model has a total conserved charge analogous to that of the continuum limit. The numerical simulation is then performed, and the results are consistent with the expectation from the continuum theory.

Several future directions can be considered.
First, it would be interesting to study the RG flows and universality. For example, one can change the lattice Hamiltonian while keeping the continuum limit equivalent, and investigate what properties are essential for monopole-fermion scattering.
Understanding how the anomaly structure and the twist operator emerge would be another important issue. Moreover, one may expect that changing the value of $\theta$ can lead to qualitatively different behavior.
Furthermore, extending our lattice model to more complex models, such as massive or interacting fermions, non-Abelian monopoles, and higher-dimensional theories, would be essential for monopole scattering in full-fledged gauge theory.
Finally, experimentally realizing our lattice model on digital or analogue quantum simulators as considered in Ref.~\cite{OBrien:2026bje} would be interesting.
One can solve the total charge conservation to have a fully fermionic representation, which would be useful for qubit-based hardware. Alternatively, if we use the rotor-fermion representation,
since the bulk part is a free fermion, one can still utilize the algorithms for state preparation developed for fermionic systems, such as~\cite{Chai:2023qpq}.

\acknowledgments
\paragraph{Acknowledgments.}

We thank Lian-Tao Wang and Hersh Singh for valuable discussions. 
L.~N. also thanks Tomoya Hayata for helpful discussion.
The numerical simulations were performed using
\texttt{TensorKit.jl}~\cite{tensorkitjl} and \texttt{MPSKit.jl}~\cite{mpskitjl}.
L.~N. is supported by JST PRESTO Grant Number JPMJPR25F5 and JST Grant Number JPMJPF2221.
A.~U. was supported by the FWO Junior Postdoctoral Fellowship (grant No.\ 12AHS26N). This work was
supported by funding from Google.org, and by the JST ASPIRE project (Grant Number JPMJAP2316).
This document was prepared using the resources of the Fermi National Accelerator Laboratory (Fermilab), a U.S. Department of Energy, Office of Science, Office of High Energy Physics HEP User Facility. Fermilab is managed by Fermi Forward Discovery Group, LLC, acting under Contract No. 89243024CSC000002.
\bibliography{refs}
\appendix

\clearpage
\onecolumngrid
\begin{center}
\textbf{Supplemental Material}
\end{center}
\vspace{0.2cm}
\twocolumngrid

\section{Folded/unfolded convention}
Here, we summarise the charge dictionary in the unfolded/folded picture.
First, we define the following charges in the unfolded picture,
\begin{align}
      \mathcal{Q}_{+,i}^{\rm (unfold)} &= \mathcal{Q}_{>0,i}^{\rm (unfold)} + \mathcal{Q}_{<0,i}^{\rm (unfold)}
      (=\mathcal{Q}_{\chi,i}^{\rm (unfold)})
      \,, 
\\
\mathcal{Q}_{-,i}^{\rm (unfold)} &= \mathcal{Q}_{>0,i}^{\rm (unfold)} - \mathcal{Q}_{<0,i}^{\rm (unfold)}\,. 
\end{align}
where 
\begin{align}
 \mathcal{Q}_{>0,i}^{\rm (unfold)} = \int_0^\infty dx \mathcal{J}^{(i)}_\chi,\quad
 \mathcal{Q}_{<0,i}^{\rm (unfold)} = \int_{-\infty}^0 dx\mathcal{J}^{(i)}_\chi.
\end{align}
Here, we represent a flavour in the subindices, as opposed to the main text.
On the other hand, the folded charges are defined as
\begin{align}
      \mathcal{Q}_{A,i}^{\rm (fold)} &= \mathcal{Q}_{R,i}^{\rm (fold)} - \mathcal{Q}_{L,i}^{\rm (fold)},\\
      \mathcal{Q}_{V,i}^{\rm (fold)} &= \mathcal{Q}_{R,i}^{\rm (fold)} + \mathcal{Q}_{L,i}^{\rm (fold)}\,,
\end{align}
where
\begin{align}
      \mathcal{Q}_{R,i}^{\rm (fold)} &= \int_0^\infty dx :\psi_{R,i}^\dagger \psi_{R,i}:\,,
      \\
      \mathcal{Q}_{L,i}^{\rm (fold)} &= \int_0^\infty dx :\psi_{L,i}^\dagger \psi_{L,i}:\,.
\end{align}

In our fold/unfold dictionary, we have
\begin{align}
      \mathcal{Q}_{A,i}^{\rm (fold)} \leftrightarrow \mathcal{Q}_{+,i}^{\rm (unfold)},\quad
      \mathcal{Q}_{V,i}^{\rm (fold)} \leftrightarrow \mathcal{Q}_{-,i}^{\rm (unfold)}\,.
\end{align}
This explains why we measure the ``axial" charges and densities in the numerical simulation to see the standard charge $\mathcal{Q}_{+,i}^{\rm (unfold)}= \mathcal{Q}_{\chi,i}^{\rm (unfold)}$ in the unfolded picture.
On the other hand, 
Ref.~\cite{Ueda:2026wvc} uses a different fold/unfold dictionary,
\begin{align}
      \mathcal{Q}_{A,i}^{\rm (fold)} \leftrightarrow \mathcal{Q}_{-,i}^{\rm (unfold)},\quad
      \mathcal{Q}_{V,i}^{\rm (fold)} \leftrightarrow \mathcal{Q}_{+,i}^{\rm (unfold)}\,,
\end{align}
and thus the authors plot ``vector" charges and densities.
The charges in our convention are summarized in Tab.~\ref{tab:charge-conventions-comparison}.
For example, the scattering with a rotor changes 
$\mathcal{Q}_{A,i}$ as $(+1,0)\to (0,-1)$, which corresponds to $\mathcal{Q}_{\chi,i}$ in our fold/unfold dictionary, meaning a flavor-1 particle becomes a flavor-2 hole.
In contrast, 
$\mathcal{Q}_{\chi,i}$  is equivalent to 
$\mathcal{Q}_{V,i}$ 
in the dictionary in \cite{Ueda:2026wvc}, and it 
changes as $(-1,0)\to (+1,0)$ in the scattering without a rotor, which implies a flavor-1 hole becomes a flavor-1 particle.

\begin{table*}
      \centering
      \caption{Summary of the charges in the folded description. The particle charge $\mathcal{Q}^{\rm (unfold)}_{\chi}$ corresponds to $\mathcal{Q}^{\rm (fold)}_{A}$ ($\mathcal{Q}^{\rm (fold)}_{V}$) in our (Ref.~\cite{Ueda:2026wvc}'s) convention.}
      \label{tab:charge-conventions-comparison}
      \begin{tabular}{c|ccc|c}
      \hline\hline
      {} & incoming & outgoing (no rotor) & outgoing (with rotor) & physical meaning
      \\
      \hline
      $Q_{R}^{\rm (fold)}$ & $(0,0)$ & $(+1,0)$ & $(0,-1)$ &  
      \\
      $Q_{L}^{\rm (fold)}$ & $(-1,0)$ &  $(0,0)$ & $(0,0)$ & 
      \\
      \hline
      $Q_{V}^{\rm (fold)}$ & $(-1,0)$ & $(+1,0)$ & $(0,-1)$ & flavor-1 hole $\to$ flavor-1 particle (Ref.~\cite{Ueda:2026wvc})
      \\
      $Q_{A}^{\rm (fold)}$ & $(+1,0)$ & $(+1,0)$ & $(0,-1)$ & 
      flavor-1 particle $\to$ flavor-2 hole (our work)
      \\
      \hline\hline
      \end{tabular}
\end{table*}
\section{Numerical details}
We use a chain of length $L=49$ for all simulations reported in the main text. For each value of $N_f$, we first compute the ground state using the DMRG and then prepare a Gaussian wave packet centered at $x_0=23$, near the middle of the chain. To probe the low-energy dynamics, we choose the central momentum $k=k_F-\delta$, with a small offset $\delta=0.24$ from the Fermi momentum $k_F=\pi$. We evolve the resulting state using TDVP. Table~\ref{tab:run-parameters} summarizes the simulation parameters and the maximum bond dimension $\chi$ used at each stage.

\begin{table}[tb]
  \centering
  \caption{Simulation parameters for the three values of $N_f$.
    All runs use $L=49$, $J=1$, and a rotor cutoff of $K=4$.
    The Gaussian wave packet has width $\sigma=8$, center $x_0=23$,
    and momentum offset $\delta=0.24$. The last two columns give
    the maximum bond dimensions used for ground-state preparation
    and real-time evolution.}
  \label{tab:run-parameters}
  \begin{ruledtabular}
    \begin{tabular}{lrrrr}
      $N_f$ & $I$ & $g/J$ & $\chi_{\max}^{\mathrm{DMRG}}$
                          & $\chi_{\max}^{\mathrm{TDVP}}$  \\
      \hline
      2 & 0.2  & 1  & 128 & 128 \\
      3 & 0.2 & 1 & 256 & 384 \\
      4 & 0.2  & 1 & 300 & 600 \\
    \end{tabular}
  \end{ruledtabular}
\end{table}

\begin{figure}[tb]
  \centering
  \includegraphics[width=\linewidth]{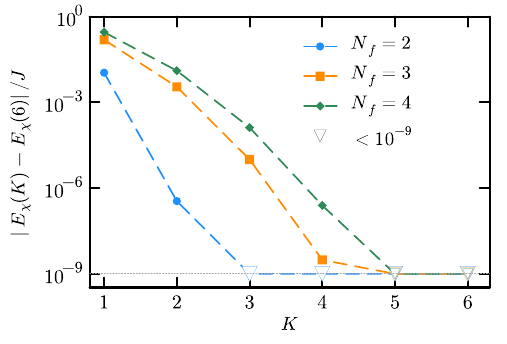}
  \caption{Ground-state energy as a function of the rotor cutoff $K$.
    For each $N_f$, the maximum DMRG bond dimension is the value
    listed in Table~\ref{tab:run-parameters}.}
  \label{fig:finiteK}
\end{figure}

The rotor Hilbert space is spanned by eigenstates of $\Pi$ with eigenvalues {$0,\pm 1/2,\pm 1,\ldots$ since $e^{\pm i\alpha/2}$ changes eigenvalues by $\pm 1/2$}. Since only a finite range of these eigenvalues carries appreciable weight in low-energy states, we truncate the rotor basis to {$-K/2 \leq \Pi \leq K/2$}, with $K=4$ in the simulations reported in the main text. 
To assess the effect of this truncation, we repeat the ground-state calculation for several values of $K$, keeping the maximum DMRG bond dimension fixed for each $N_f$. Figure~\ref{fig:finiteK} shows the resulting dependence of the ground-state energy on $K$. The low-energy physics near the ground state therefore gets little effect from the finite-$K$ truncation.

\section{Free fermion in the twisted sector on the lattice}
The local charge profiles in Figs.~\ref{fig:Nf2} and~\ref{fig:Nf34} reveal that the flavor charges carried by the outgoing excitations are peculiar in a usual sense. To probe whether these excitations propagate as fermions in a twisted sector, we examine the correlation between an incoming fermion and a rotor-dressed outgoing fermion.

In the unfolded continuum geometry, an outgoing fermion at position $x>0$ carries the rotor phase evaluated at the time the fermion passed through the contact. The corresponding dressed field is
\begin{equation}
    \mathcal{O}_i(t,x)
    = e^{i\alpha(t-x/v_F)}\chi_i(t,+x).
\end{equation}
Once this phase is included, the fermion is expected to propagate freely. The time-ordered correlator of the dressed field with an incoming fermion at $-x$ should therefore reduce to the free propagator $G_0$ over the unfolded distance $2x$~\cite{loladze2025monopole,Loladze:2025jsq},
\begin{equation}
    \bigl\langle \mathrm{T}\,
    \mathcal{O}_i(t,x)\chi_j^\dagger(t',-x)\bigr\rangle
    = \delta_{ij}\,G_0(t-t',2x).
\end{equation}

To test this prediction on the lattice, we take the two fermion fields at equal times, $t=t'$, and fold the geometry about the contact. Choosing the time origin so that the rotor phase is evaluated at time zero, we obtain the flavor-1 correlator
\begin{equation}
    G_1(x)
    = \bigl\langle U(0)\,R_1(x,\tau_x)\,B_1(x,\tau_x)
      \bigr\rangle_0,
    \qquad \tau_x = \frac{x}{2J},
\end{equation}
where $x$ is the distance from the contact and $\langle\cdots\rangle_0$ denotes an expectation value in the ground state $|\psi_0\rangle$. ${2J}$ originates from the speed of light for a free fermion. The operator $U=(S^+)^2$ raises the rotor index by two. The four-site filters $R_1(n-\frac{3}{2})=\frac{1}{8}(c^{(1)}_{n-1} + 3c^{(1)}_{n}+3c^{(1)}_{n+1}+c^{(1)}_{n+2})$ and $B_1(n-\frac{3}{2})=\frac{(-1)^n}{8}(c^{(1)}_{n-1} - 3c^{(1)}_{n}+3c^{(1)}_{n+1}-c^{(1)}_{n+2})$ approximate the Gaussian wavepacket of outgoing annihilation field and the incoming creation field, respectively. Both use the weights $(1,3,3,1)/8$ to form a localized envelope from the flavor-1 lattice fermions, with an additional factor of $(-1)^{j-1}$ at site $j$ for the incoming field. This envelope is a four-site approximation to the Gaussian wave packet used in the main text. $G_1(x)$ can then be evaluated by sandwiching $R_1$ and $B_1$ by the time-evolved state  $e^{-iH\tau_x}|\psi_0\rangle$ and $e^{-iH\tau_x}U^\dagger|\psi_0\rangle$ to time $\tau_x$.

\begin{figure}[tb]
    \centering
    \includegraphics[width=\linewidth]{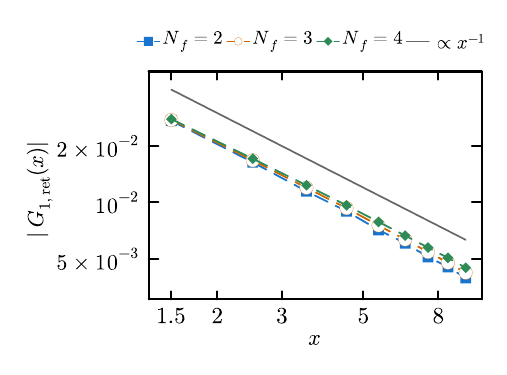}
    \caption{The time-ordered correlation function of the flavor 1 fermion with the rotor. The gray solid line represents the power-law decay expected from a propagator of a free fermion. }
    \label{fig:Gret}
\end{figure}

For $N_f=2$, $3$, and $4$, we find that $G_1(x)$ decays as $1/x$, as shown in Fig.~\ref{fig:Gret}. This is the spatial decay expected for the equal-time free-fermion propagator. Its appearance in the rotor-dressed correlator supports the field-theory picture in which the rotor imposes a conformal boundary condition that places the outgoing fermion in a twisted sector.

\end{document}